\documentclass[11pt]{article}
\usepackage[letterpaper,margin=1in]{geometry}
\usepackage{amsmath,amssymb,amsthm}
\usepackage{bbm,dsfont}
\usepackage{booktabs}
\usepackage{float}
\usepackage[expansion=false]{microtype}
\usepackage[hidelinks]{hyperref}

\hypersetup{
  pdftitle={Optimal Locally Repairable Codes via Matrix-Product Algebraic-Curve Construction},
  pdfauthor={Yudi Qi, Liming Ma},
  pdfkeywords={Algebraic curves, Algebraic-geometric codes, Matrix-product codes, Locally repairable codes}
}
\newtheorem{theorem}{Theorem}[section]
\newtheorem{proposition}[theorem]{Proposition}

\newtheorem{lemma}[theorem]{Lemma}
\newtheorem{definition}[theorem]{Definition}
\theoremstyle{definition}

\theoremstyle{remark}
\newtheorem{remark}[theorem]{Remark}

\newcommand{\Rmnum}[1]{\ifcase#1\or I\or II\or III\or IV\or V\else ?\fi}

\newcommand{\F}{\mathbb{F}}
\newcommand{\Z}{\mathbb{Z}}
\newcommand{\Pone}{\mathbb{P}^1}
\newcommand{\cV}{\mathcal{V}}
\newcommand{\PP}{\mathcal{P}}

\newcommand{\RS}{\operatorname{RS}}
\newcommand{\GRS}{\operatorname{GRS}}
\newcommand{\floor}[1]{\left\lfloor #1\right\rfloor}
\newcommand{\ceil}[1]{\left\lceil #1\right\rceil}

\newcommand{\tA}{\widetilde{A}}
\newcommand{\tC}{\widetilde{C}}
\newcommand{\f}{\mathbf{f}}

\title{Optimal Locally Repairable Codes via Matrix-Product Algebraic-Curve Construction}
\author{Yudi~Qi, Liming~Ma}
\date{}

\begin{document}
\maketitle

\begin{abstract}
  Over the past decade and more, locally repairable codes have found increasingly wide applications
  in the fields of large-scale storage and communications, and the construction of locally
  repairable codes has accordingly become a subject of growing attention. Among various approaches,
  algebraic geometry codes represent an important construction route. However, limited by the size
  of affine planes and the intrinsic Hasse--Weil upper bound of curves, the length of locally
  repairable codes constructed in this manner rarely reaches beyond the square order, and their
  error-correcting capability and information-carrying capacity are thus constrained.

  In this paper, we incorporate the method of matrix product codes into our framework, and modify
  the conventional construction paradigm of algebraic geometry codes, where a single function is
  evaluated at distinct rational places, by allowing repeated use of rational places with different
  functions evaluated thereon, thereby greatly boosting the code length.

  In addition, following the method of algebraic geometry codes, we equip the construction
  ingredients of this new family of codes with two structures. Under the first structure, we employ
  the projective line and elliptic curves to construct one family of locally repairable codes each,
  with code lengths attaining the square order, which is far larger than the Hasse--Weil upper bound
  of either curve. Under the second structure, we use an Artin--Schreier curve to construct a family
  of locally repairable codes with code lengths attaining the cubic order.

\end{abstract}

\section{Introduction}
\label{sec:introduction}

Nodes used in large-scale storage and communication systems number in the thousands upon thousands,
and a portion of them often fail due to faults. An erasure code can rebuild a failed node from the
surviving ones, but a classical MDS code reads a number of nodes proportional to its dimension,
which at this scale is a burden on the network. Locally repairable codes, or LRCs, retain the
global redundancy while making the repair local: every coordinate is required to lie in a small
group of coordinates that determine it, so that one failure is repaired by reading only that group.
When failures are not isolated the requirement becomes $(r,\delta)$-locality, under which any
$\delta-1$ erasures inside the group are still correctable. The price is a loss of minimum distance,
quantified by a Singleton-type bound, and the codes attaining this bound, called optimal, are the
subject of the present paper.

\subsection{Some Known Results}
\label{sec:known}

Every code in this literature is measured against the same inequality, the Singleton-type bound,
derived for $r$-LRCs by Gopalan \emph{et al.}~\cite{Gopalan} and extended to $(r,\delta)$-locality
by Prakash \emph{et al.}~\cite{Prakash} and Kamath \emph{et al.}~\cite{Kamath}. The most productive
source of optimal LRCs has been the evaluation of functions on curves. Tamo and Barg~\cite{TamoBarg}
evaluated the polynomials of degree less than $k$ on the members of a partition of $\F_q$ into sets
of size $r+1$ on which a fixed polynomial of degree $r+1$ is constant, and obtained codes of length
$n\le q$ with $(r+1)\mid n$ that meet the bound for every admissible $k$. One construction therefore
covers the whole segment between the smallest and the largest distance, and it is this flexibility,
rather than the optimality of a single point, that the later work has tried to preserve. The same
idea extends to $(r,\delta)$-locality, and Gao and Yang~\cite{GaoYang} pushed the length slightly
past the field size, to $q-1+\delta$ for all $r,\delta\ge2$ with $(r+\delta-1)\mid(q-1)$, and to
$q+\delta$ under additional conditions on $p$ and $r+\delta-1$; the gain over $q$ is $\delta$, so it
is a constant gain unless $\delta$ grows with $q$.

Replacing the polynomials by functions on a curve generalizes the construction and at the same time
shows its limit. Barg, Tamo and Vl\u{a}du\c{t}~\cite{BTV} read the locality off from a covering map,
chose the evaluation space by the Riemann--Roch theorem, and obtained asymptotically good LRCs from
curves of high genus and from towers of function fields; Barg, Haymaker, Howe, Matthews and
V\'arilly-Alvarado~\cite{BargHaymakerEtAl} treated the curve and surface cases systematically, and
Munuera, Ten\'orio and Torres~\cite{MunueraTenorioTorres} used curves with separated variables. In
every one of these codes a message is a single function and a codeword is the vector of its values
at $m$ distinct places, so that $m$, and with it the length, cannot exceed the number $N(E)$ of
rational places of the curve, which by the Hasse--Weil bound \eqref{eq:Hasse-Weil-Bound} is at most
$q+1+2g\sqrt{q}$.

To make $N(E)$ large one takes a curve with many rational points and a large group of automorphisms,
and lets the repair groups be the fibers of a quotient map. Jin, Ma and Xing~\cite{JMX} did this for
the projective line and obtained optimal $r$-LRCs of length at most $q+1$ for a range of localities
far wider than the polynomial construction allows. Li, Ma and Xing~\cite{LMX} did it for elliptic
curves, where the group law ensures that every fiber is a repair group, and reached lengths close to
$q+2\sqrt{q}$ for $r\in\{2,3,5,7,11,23\}$, the extreme value $2\sqrt{q}$ being attained by maximal
curves; Ma and Xing~\cite{MX} determined the group structure of the automorphism groups of elliptic
curves and enlarged the set of admissible localities accordingly, and Huang and
Zhao~\cite{HuangZhao} carried the method to hyperelliptic curves of genus two, reaching lengths
close to $q+4\sqrt{q}$ for $(r+1)\mid240$. Each increment of the genus buys about $2\sqrt{q}$ of
length, while the localities that the automorphism group can serve become sparser as the genus
grows.

Surfaces leave more room. Salgado, V\'arilly-Alvarado and Voloch~\cite{SVV} obtained optimal
$3$-LRCs of length $4q$ from the products $\mathbb{A}^{r-1}\times\mathbb{A}^1$ and
$\Pone\times\Pone$, and the surface constructions of~\cite{BargHaymakerEtAl} give codes whose
distance is small but whose parameters are otherwise out of reach of the curve methods. A different
way of detaching the length from the number of rational points is to lift, that is, to evaluate on
the lines of the ambient space rather than at the points of the curve and to use those lines for the
local recovery; this was carried out for the Hermitian case by L\'opez \emph{et
al.}~\cite{Lopez2021} and for general curves by Matthews, Morrison and Murphy~\cite{Matthews2024}.

The length is nevertheless not free. Guruswami, Xing and Yuan~\cite{GXY} proved that an optimal
$q$-ary $r$-LRC with constant locality and distance proportional to the length satisfies $n=O(q)$,
and the super-linear lengths obtained by Cai \emph{et al.}~\cite{Cai} and by Kong, Wang and
Ge~\cite{Kong} are available only for prescribed small distances. For $(r,\delta)$-locality this
barrier was passed only recently, when Gao, Shi and Fang~\cite{GaoShiFang} extended the elliptic and
hyperelliptic frameworks to $\delta\ge3$: they obtained optimal $(r,3)$- and $(2,\delta)$-LRCs with
lengths close to $q+2\sqrt{q}$, optimal $(4,3)$-LRCs close to $q+4\sqrt{q}$, optimal
$(g+1-g',\,g+1+g')$-LRCs of length up to $q+2g\sqrt{q}$, and finally families of quadratic length
from superelliptic curves. Even in the last case the length is the number of places at which the
functions are evaluated, so that it is still the genus, and not the evaluation map, that sets the
scale.

Curves are not the only instrument, however. Matrix-product codes, which assemble a long code out of
several short ones by means of a matrix over the alphabet, have proved to be an equally effective
tool for optimal LRCs, and their theory was developed long before the storage problem, in the
classical setting of constructing new linear codes from old.

For an $\rho\times s$ matrix $A$ over $\F_q$ and codes $C_0,\dots,C_{\rho-1}$ of length $\ell$, the
matrix-product code $[C_0,\dots,C_{\rho-1}]A$ consists of the words
$\big(\sum_i a_{ij}c_i\big)_{j=1}^s$, has length $\ell s$, and contains the direct sum, the
$(u\mid u+v)$ construction and the product codes as special cases; it was introduced in this
generality by Blackmore and Norton~\cite{BlackmoreNorton}. Two properties have to be controlled, and
both were settled there at least in part: the dimension, which equals $\sum_i k_i$ as soon as $A$ is
non-singular by columns, and the distance, for which the bound $d\ge\min_i\{d_i\,d(A_i)\}$ is
expressed through the distances of the constituents and of the code spanned by the first $i$ rows of
$A$. Later work refined both: Hernando, Lally and Ruano~\cite{HernandoLallyRuano} constructed and
decoded matrix-product codes whose constituents are nested, and Hernando and
Ruano~\cite{HernandoRuano} allowed the entries of $A$ to be units of a polynomial ring, which
produces codes whose distance exceeds what the earlier bounds predict.

One feature of the construction matters here more than the others: the length is the product
$\ell s$, so that the number of columns of $A$ multiplies whatever length the constituents already
have. With MDS constituents of length $q+1$ and as many columns as the field allows, the product
reaches lengths far beyond $q$, and with a matrix chosen so that the bound above is tight, the
result is again MDS. It is this property that has made matrix-product codes a natural instrument for
building long LRCs.

Luo, Ezerman and Ling~\cite{LEL} were the first to use the construction for this purpose. Taking as
constituents either MDS codes or optimal LRCs of small length, and choosing $A$ non-singular by
columns, they obtained two infinite families of $q$-ary optimal $(r,\delta)$-LRCs of length up to
$q^2+q$, and a third family whose lengths are unbounded and not divisible by $r+\delta-1$, a
condition that the polynomial and the cyclic constructions had always imposed. The codes are optimal
for a flexible range of $r$ and $\delta$, and they show that the matrix-product operation preserves
optimality when the constituents are optimal and $A$ is chosen so that the distance bound is
attained. The same operation has since been carried to the quantum setting, where dual-containing
matrix-product codes yield optimal quantum $(r,\delta)$-LRCs~\cite{QuantumMPLRC}.

A parallel line evaluates monomials on Cartesian products of multiplicative subgroups: the
monomial-Cartesian codes of Galindo, Hernando and Mart\'{\i}n-Cruz~\cite{GHM} have lengths up to
$q^2+q$, locality $r+\delta-1\le q$ and subfield subcodes over smaller fields, and they recover the
parameters of some of the matrix-product families, as is natural since a Cartesian product is the
point set of a product construction.

\subsection{Our Motivation and Results}
\label{sec:motivation}

The motivation of this paper starts from a limitation of the algebraic-geometric code. In
algebraic-geometric codes, a message corresponds to a function space $V$, and codewords are formed
by evaluating each function in this space at a set of distinct rational places $P_1, \dots, P_m$;
consequently, the code length equals the number $m$ of places employed, which cannot exceed the
Hasse--Weil upper bound $q+1+2g\sqrt{q}$, where $g$ denotes the genus of the curve.

Matrix product codes offer an approach to break through this limitation. For a matrix product code
$[C_0, \dots, C_{\rho-1}] A$, the message consists of $\rho$ codewords, one selected from each
$C_i$; the $j$-th block of a codeword is a linear combination $\sum_i a_{ij} c_i$ of these message
codewords, with the combination coefficients taken from the $j$-th column of matrix $A$. The blocks
are thus coupled with one another: a single message codeword can contribute to multiple blocks, and
bears different weighting coefficients in different blocks.

The core idea of this paper is to apply this operation to function-valued codewords: the
components of the resulting codeword are functions over the function field $E$, and each component
is evaluated only at places lying in the fiber corresponding to a chosen place of the base field.
Since the same place on the base field can be selected multiple times, each paired with a distinct
function, the rational places of the curve can be reused. Accordingly, the code length $\ell s$ can
exceed the total number $N(E)$ of rational places of the function field $E$, and thereby break the
constraint of the Hasse--Weil bound.

Following this line of reasoning, we elaborate the construction framework of this paper in Section
3. However, this framework cannot directly produce the parameters of the constructed codes, so a
methodology for deriving the code parameters is required. We intend to follow the analytical
paradigm of algebraic geometry codes: the parameters of an algebraic geometry code are fully
determined by two properties of its construction ingredients: the evaluation map is injective
provided that the divisor degree $\deg G < m$; and any non-zero element in the Riemann--Roch space
$L(G)$ has at most $\deg G$ zeros.

Both of the above two conclusions are propositions concerning the zeros and poles of functions,
namely conditions imposed on the construction ingredients of algebraic geometry codes. With these
conditions, the dimension and minimum distance of the resulting codes can be derived.

In the same spirit, we isolated two structures of the construction ingredients of our framework,
under which the code parameters $n$, $k$, $d$ and $(r,\delta)$ are given by formulas.
Structure~\Rmnum{1} describes the case in which the columns of $\tA$ are proportional, the values
$z_j(Q_j)$ and the nodes $\omega_j(P_{j,b})$ are pairwise distinct, and $s\ge(\rho-1)(\ell-t+1)$.
Two families are constructed via this structure, from a Singer cycle on $\Pone$ and from the
elliptic curve $y^2=x^3-x$ ; both have length $qs$, exceeding the Hasse--Weil bound and reaching the
order of $O(q^2)$.

Since Structure~\Rmnum{1} forces both $\ell$ and $s$ to be bounded above by $q$, the code length
cannot exceed the order $O(q^2)$. Structure~\Rmnum{2} is constructed precisely to address this
problem: it allows the number of fibers $\ell$ to surpass $q$, but at the cost that the structure is
extremely complicated and difficult to understand. We construct an explicit family of codes
satisfying Structure~\Rmnum{2}, which has code length of order $O(q^3)$ and code rate of order
$O(1)$. To the best of our knowledge, this is the first construction of locally repairable codes
with code length of order $O(q^3)$ using a single algebraic curve.

The paper is organized as follows. Section~\ref{sec:prelim} collects the preliminaries on function
fields, algebraic-geometric codes, matrix-product codes, locally repairable codes and Reed--Solomon
codes. Section~\ref{sec:framework} introduces the framework of matrix-product algebraic-curve codes.
Section~\ref{sec:structure1} states Structure~\Rmnum{1}, derives the parameters of the codes
satisfying it, and presents the two families from the projective line and from an elliptic curve;
Section~\ref{sec:structure2} states Structure~\Rmnum{2}, derives the parameters in that case, and
presents the family from Artin--Schreier extensions. Section~\ref{sec:conclusion} concludes the
paper.

\section{Preliminaries}
\label{sec:prelim}

Throughout this section and the rest of this paper, $\F_q$ denotes the finite field of
characteristic $p$ with $q$ elements. For a linear code $C \subseteq \F_q^n$ and a subset
$R \subseteq [n] = \{1, \dots, n\}$, let $C|_R$ denote the punctured code obtained by restricting
$C$ to the coordinates in $R$.
\subsection{Algebraic Function Fields, Riemann--Roch Spaces, and AG Codes}
\label{sec:ff}

A field $E/\F_q$ is called a \emph{function field} if $E$ is a finitely generated extension of
$\F_q$ of transcendence degree one and $\F_q$ is algebraically closed in $E$; the field $\F_q$ is
then its \emph{constant field}. Every such $E$ has a smooth projective model, unique up to
birational equivalence, and we pass between $E$ and its model without further comment; we refer to
\cite{Stichtenoth} for the proofs of the facts recalled below.

A \emph{place} of $E$ is the maximal ideal $P$ of a valuation ring
$\mathcal{O}_P=\{z\in E: v_P(z)\ge 0\}$ of $E$, where $v_P: E\to\Z\cup\{\infty\}$ is the associated
discrete valuation; a function $z$ is \emph{regular} at $P$ when $v_P(z)\ge0$. The \emph{degree} of
$P$ is $\deg P:=[\mathcal{O}_P/P:\F_q]$, and $P$ is called \emph{rational} when $\deg P=1$; rational
places correspond to rational points of the model, and we do not distinguish between the two. We
write $\mathbb{P}_E$ for the set of places of $E$ and $N(E)$ for the number of its rational places,
which satisfies the Hasse--Weil bound
\begin{equation}
  \label{eq:Hasse-Weil-Bound}
  N(E)\le q+1+2g\sqrt{q},
\end{equation}
where $g$ is the genus of $E$.

Let $E'/E$ be a finite extension, and let $P'\in\mathbb{P}_{E'}$, $P\in\mathbb{P}_E$. One says that
$P'$ \emph{lies over} $P$, written $P'\mid P$, if $\mathcal{O}_{P'}\cap E=\mathcal{O}_P$, i.e. if
$v_{P'}(z)=e(P'\mid P)v_P(z)$ for all $z\in E^\times$ with a positive integer $e(P'\mid P)$, the
\emph{ramification index}. The \emph{residue degree} is
$f(P'\mid P):=[\mathcal{O}_{P'}/P':\mathcal{O}_P/P]$, and the extensions of $P$ satisfy the
fundamental equality $\sum_{P'\mid P}e(P'\mid P)f(P'\mid P)=[E':E]$. When $e(P'\mid P)=1$ the
extension $P'$ is \emph{unramified} over $P$; if moreover $f(P'\mid P)=1$, then $P$ is said to
\emph{split} in $E'$. For a Galois extension $E'/E$, a place $P$ is \emph{completely split} in $E'$
when it has exactly $[E':E]$ extensions, and the set of these extensions is called the \emph{fiber}
of $P$.

The \emph{divisor group} $\operatorname{Div}(E)$ is the free abelian group on $\mathbb{P}_E$; for
$D=\sum_Pn_PP$ its degree is $\deg D=\sum_Pn_P\deg P$, and for $f\in E^\times$ the \emph{principal
divisor} is $(f)=\sum_P v_P(f)P$, which has degree zero. Writing $(f)_0=\sum_P\max\{0,v_P(f)\}P$ and
$(f)_\infty=\sum_P\max\{0,-v_P(f)\}P$ for the zero and pole divisors, one has
$\deg(x)_\infty=[E:\F_q(x)]$ for every $x\in E\setminus\F_q$. For a divisor $D$ the
\emph{Riemann--Roch space} is
$$
  \mathcal{L}(D)=\{f\in E^\times:\ (f)\ge -D\}\cup\{0\},
$$
a finite-dimensional $\F_q$-vector space; we write $\dim\mathcal{L}(D)$ for its dimension.

Now let $P_1,\dots,P_m$ be distinct rational places of $E$, put $\PP=\{P_1,\dots,P_m\}$, let $G$ be
a divisor whose support is disjoint from $\PP$, and let $\cV\subseteq\mathcal{L}(G)$ be a subspace.

\begin{definition}
  \label{def:AG_code}
  The image of the evaluation map $\operatorname{ev}_{\PP} : \cV \to \F_q^m$,
  $\operatorname{ev}_{\PP}(f) = (f(P_1), \dots, f(P_m))$, is the \emph{functional
  algebraic-geometric code}
  $$
    C(\PP, \cV) = \{ \operatorname{ev}_{\PP}(f) \mid f \in \cV \}.
  $$
\end{definition}

\subsection{Matrix-Product Codes}
\label{sec:matrix-product codes}

Let $A \in \F_q^{\rho \times s}$ be a $\F_q$-matrix. For length-$\ell$ codes
$C_0, \dots, C_{\rho-1}$, the matrix-product code is
$$
  [C_0, \dots, C_{\rho-1}] A = \left\{ \left( \sum_{i=0}^{\rho-1} a_{ij} c_i \right)_{j=1}^s :\ c_i \in C_i \right\}
$$
with length $\ell s$. It has $s$ blocks, and each block contains $\ell$ coordinates. We refer to
\cite{BlackmoreNorton} for the basic theory of this construction, in particular for the lower bounds
on its minimum distance in terms of the codes $C_i$ and the matrix $A$.

\begin{remark}
  \label{rem:MP-over-function-field}
  In the present paper the matrix $A$ is allowed to have entries in an extension field of $\F_q$
  (namely, in the function field $E$), and the codes $C_i$ are allowed to be $\F_q$-subspaces of
  $E^\ell$. The construction above is then understood formally: for each $j$, the $j$-th block is
  the $E$-linear combination $\sum_i a_{ij}c_i$ of the codewords $c_i$, computed in $E^\ell$. No
  property of $A$ beyond its $\F_q$-linearity is used, so all the rank criteria below remain
  statements about $\F_q$-linear maps.
\end{remark}

\subsection{Locally Repairable Codes}

\begin{definition}
  \label{def:locality}
  Let $C \le \F_q^n$ be a linear code. A coordinate $i \in [n]$ is said to have
  $(r,\delta)$-locality if there exists a set $R_i \subseteq [n]$ such that
  $$
    i \in R_i, \qquad |R_i| \le r + \delta - 1, \qquad d(C|_{R_i}) \ge \delta.
  $$
  The set $R_i$ is called a \emph{local repair group} of $i$, and $C|_{R_i}$ is the corresponding
  local code. The code $C$ is called an $(r,\delta)$-\emph{locally repairable code}, or
  $(r,\delta)$-\emph{LRC}, if every coordinate has $(r,\delta)$-locality.
\end{definition}

The local code can correct any $\delta-1$ erasures in its repair group. We shall use the following
lemma:

\begin{lemma}
  \label{lem:locality_criterion}
  Let $C \le \F_q^n$, and suppose that subsets $R_1,\dots,R_m$ cover $[n]$. If, for every $j$,
  $$
    |R_j| \le r + \delta - 1 \quad\text{and}\quad d(C|_{R_j}) \ge \delta,
  $$
  then $C$ is an $(r,\delta)$-LRC. In particular, it is sufficient that every $C|_{R_j}$ be an
  $[r+\delta-1, r, \delta]_q$ MDS code.
\end{lemma}

\begin{proof}
  For each $i \in [n]$, choose $j$ with $i \in R_j$. Then $R_j$ satisfies
  Definition~\ref{def:locality} and is a local repair group of $i$. The final assertion follows from
  the parameters of an MDS code.
\end{proof}

A $q$-ary $(r,\delta)$-LRC with parameters $[n,k,d]_q$ satisfies the Singleton-type bound
\begin{equation}
  \label{eq:singleton-type-bound}
  d \le n - k + 1 - \left( \ceil{\frac{k}{r}} - 1 \right)(\delta - 1),
\end{equation}
see \cite{Prakash,Kamath}. A code with minimum distance attaining \eqref{eq:singleton-type-bound} is
called \emph{optimal}.

\subsection{Reed--Solomon Code}

For a tuple $A = (\alpha_1, \dots, \alpha_m)$ of distinct elements of $\F_q$, a multiplier vector
$v = (v_1, \dots, v_m) \in (\F_q^*)^m$, and $1 \le k \le m$, the \emph{Generalized Reed--Solomon
Code}, or GRS code, is defined as
$$
  \GRS_k(A, v) = \left\{ \left( v_j f(\alpha_j) \right)_{j=1}^m :\ f \in \F_q[T],\ \deg f < k \right\}.
$$
The \emph{Reed--Solomon code} $\RS_k(A)$, or RS code, is obtained by taking all multipliers equal to
$1$. Both codes are MDS.

\begin{remark}
  \label{rem:GRS-formal}
  In Section~\ref{sec:framework} we apply the notation $\GRS_t(\zeta,\omega^i)$ to a tuple
  $\zeta=(z_1,\dots,z_\ell)$ of functions and a tuple $\omega^i=(\omega_1^i,\dots,\omega_\ell^i)$ of
  functions, and we do so formally, without requiring the multipliers to be nonzero scalars:
  $\GRS_t(\zeta,\omega^i)$ denotes the set of vectors $\bigl(\omega_j^i f(z_j)\bigr)_{j=1}^\ell$
  with $f\in\F_q[T]$, $\deg f<t$. This is an $\F_q$-subspace of $E^\ell$, and it is the image of the
  evaluation map of the polynomials of degree less than $t$ at the points $z_j$, scaled
  coordinatewise. If a multiplier vanishes at its evaluation place, that component contributes zero
  to the corresponding coordinate.
\end{remark}

\section{Framework of Matrix-Product Algebraic-Curve Codes}
\label{sec:framework}

In this section, we complete the framework for constructing $(r,\delta)$-LRCs by adopting the
matrix-product method in AG codes.

Let $q$ be a prime power. Let $\mathcal{C}_E$ be a curve over $\F_q$ and $\mathcal{C}_F$ its Galois
subcover, corresponding to a Galois extension of function fields $E/F$ of degree $s$.

Let $Q_1, \dots, Q_\ell$ be a sequence of rational places in $F$ , all of which split completely in
$E$. Denote the fiber lying over $Q_j$ as $\PP_j:=\{P_{j,1}, \cdots, P_{j,s}\}$. Arrange all these
split places as follows:
$$
  \{P_{1,1}, \dots, P_{\ell,1}, P_{1,2}, \dots, P_{\ell,2}, \dots, P_{1,s}, \dots, P_{\ell,s}\},
$$
and denote this ordered sequence as $\PP$.

Now choose $\ell$ functions $\omega_1, \dots, \omega_\ell \in E$ such that $\omega_j$ is regular at
$P_{j,1}, \dots, P_{j,s}$ for all $1 \le j \le \ell$. Choose $z_1, \dots, z_\ell\in F$ satisfying
that $z_j$ is regular at $Q_j$. Choose an positive integer $\rho$ and $\rho s$ functions
$\{a_{i,b}\}_{0\le i\le \rho-1,1\le b\le s}$, such that any $a_{i,b}$ is regular at
$P_{1,b},\dots,P_{\ell,b}$. Finally, fix a positive integer $t$, then our code is defined as
\begin{equation}
  \label{eq:mp-ac code}
  \begin{aligned}
    C=\Bigl\{&\bigl(\cdots,c_{j,b}=
      \sum_{i=0}^{\rho-1}(a_{i,b}\omega_j^if_i(z_j))(P_{j,b}),\cdots\bigr)
      _{1\le j\le\ell,\ 1\le b\le s}\ \Bigm|\\
    & f_0\in \F_q[T]_{t+1},\ f_i\in\F_q[T]_t\text{ for }i\ge 1\Bigr\}\subseteq \F_q^{\ell s},
  \end{aligned}
\end{equation}
where $\F_q[T]_u$ is the set of polynomials with degree less than $u$. The message space is
$$
  \mathcal{W}=\F_q[T]_{t+1}\oplus\bigl(\F_q[T]_t\bigr)^{\rho-1},
$$
and the encoding map is defined as
$$
  \Phi:\ \f=(f_0,\cdots,f_{\rho-1})
    \mapsto (\cdots,c_{j,b}=\sum_{i=0}^{\rho-1}(a_{i,b}\omega_j^if_i(z_j))(P_{j,b}),\cdots)
    _{1\le j\le\ell, 1\le b\le s}.
$$

There is another way to describe the construction above. Let
$\omega = (\omega_1, \dots, \omega_\ell)$ and $\zeta = (z_1, \dots, z_\ell)$ be function vectors of
length $\ell$, define
$$
  \omega^i:=(\omega_1^i, \dots, \omega_\ell^i),\ i\ge 1
$$
and formally define the following \textit{function-value codes}
$$
  \tC_0=\RS_{t+1}(\zeta)=\{(f_0(z_1),\cdots,f_0(z_\ell))\ \mid\ f_0\in\F_q[T]_{t+1}\},
$$
$$
  \tC_i=\GRS_t(\zeta,\omega^i)=\{(\omega_1^if_i(z_1),\cdots,\omega_\ell^if_i(z_\ell))\ \mid\ f_i\in\F_q[T]_t\},\ i\ge 1.
$$
$\tC_0$ and $\tC_i$ are not real \textit{codes}, as they are subsets of $E^\ell$ rather than
$\F_q^\ell$, thus we call them function-value codes.

Choose a positive integer $\rho$, and take a function-value matrix
$$
  \tA=(a_{i,b})_{0\le i\le \rho-1,\ 1\le b\le s}\in E^{\rho\times s}
$$
with $a_{i,b}$ regular at $P_{1,b},\dots,P_{\ell,b}$, and take the function-value matrix-product
code
$$
  \tC:=[\tC_0,\tC_1,\dots, \tC_{\rho-1}]\tA,
$$
where the matrix-product rule is the same as the definition in
Section~\ref{sec:matrix-product codes}. Each \textit{word} $\tilde{c}\in \tC$ has form
$$
  \tilde{c}=(\cdots,\tilde{c}_{j,b}=\sum_{i=0}^{\rho-1}a_{i,b}\omega_j^if_i(z_j),\cdots)_{1\le j\le \ell,\ 1\le b\le s},
$$
where $f_0\in\F_q[T]_{t+1}$ and $f_i\in\F_q[T]_t$ for $i\ge 1$.

Finally, for each $\tilde{c}\in \tC$, evaluate the function $\tilde{c}_{j,b}$ at $P_{j,b}$, then we
obtain a word in \eqref{eq:mp-ac code}.

\begin{definition}
  \label{def:MP_AC_Code}
  Take a finite ordered sequence $\PP$ of $\ell s$ rational places from the algebraic curve
  $\mathcal{C}_E$ with function field $E$. Let $\tC_0,\cdots,\tC_{\rho-1}$ be subspaces of $E^\ell$,
  and let $\tA$ be a matrix in $E^{\rho\times s}$, such that the $j$-th coordinate of every word in
  $\tC_i$ and the entry $a_{i,b}$ are regular at $P_{j,b}$ for all $i,j,b$. Take the function-value
  matrix-product code
  $$
    \tC:=[\tC_0,\cdots,\tC_{\rho-1}]\tA.
  $$
  For each $\tilde{c}\in\tC$, evaluating the coordinate functions of $\tilde{c}$ at the
  corresponding rational places in $\PP$ in the prescribed order yields an element of
  $\F_q^{\ell s}$. The set of all elements obtained in this way forms a subspace of $\F_q^{\ell s}$,
  denoted by
  $$
    C=C(\PP,\tC),
  $$
  which is called a matrix-product algebraic-curve code, or \emph{MP-AC Code}.
\end{definition}

In the remainder of this paper, for a subsequence $\PP'$ of $\PP$, we denote by $C|_{\PP'}$ the
restriction of the code $C$ to the corresponding coordinates.

Owing to $\tC_i=\GRS_t(\zeta,\omega^i)$, we may refer to the code $C$ constructed earlier as the
\textit{$\GRS(\zeta,\omega^i)$-MP-AC code}. Since evaluation and the matrix-product operation are
$\F_q$-linear, $C$ is an $\F_q$-linear code of length $n=\ell s$.

\begin{remark}
  \label{rem:MP-AC-repetition}
  In the above discussion, we did not forbid repetitions among the $Q_j$. In fact, it is precisely
  by repeatedly selecting evaluation places that we make the final code length exceed the number of
  distinct selected rational places. Also because places may repeat, $\PP$ is in fact an indexed
  sequence of length $\ell s$, rather than a set with repetitions removed.
\end{remark}

\section{Structure \Rmnum{1} and Explicit Families}
\label{sec:structure1}

We have just defined our MP-AC codes in the previous section. However, it is simply a rudimentary
framework, as we cannot obtain any parameter of $C$ from it, such as the dimension and minimum
distance. We are going to solve this problem in the following sections.

Recall the definition of AG codes in Definition~\ref{def:AG_code}, we can extract three construction
ingredients: the function field, the function space, and the evaluation places. When the function
space $\cV$ is the subspace of a $\mathcal{L}(G)$, where $\deg(G)$ is less than the number of
evaluation places $n$, then the encoding map is an injection, thus the dimension of the code equals
$\dim_{\F_q}(\cV)$, and the minimum distance is no less than $n-\operatorname{deg(G)}$.

Properties such as ``the function space is contained in the Riemann--Roch space of some divisor''
and ``the degree of the divisor is less than the number of evaluation points'' describe certain
features of the construction ingredients. When the construction ingredients satisfy these
properties, the parameters of the code $C$ can be obtained conveniently. We refer to this collection
of properties as a \textit{structure} of the construction ingredients.

From the framework in the previous section, we can extract the following construction ingredients:
the function field extension $E/F$, the place sequence $\PP$, the function vectors $\zeta$,
$\omega$, and the matrix $\tA$. In this and the next section, we will give two structures of our
construction ingredients; for codes whose construction satisfies these structures, their parameters
can be obtained by explicit formulas.

\subsection{Structure \Rmnum{1} and the Parameters of the Code}

The restriction of a codeword to the fiber $\PP_j$ depends on the message only through the $\rho$
scalars $f_i(z_j(Q_j))$; for brevity we write
$$
  \xi_j:=z_j(Q_j),\qquad 1\le j\le \ell ,
$$
so that the restriction $C_{\PP_j}$ is determined by $f_0(\xi_j),\dots,f_{\rho-1}(\xi_j)$.

Suppose now that the columns of $\tA$ are proportional to one another, say $a_{i,b}=\mu_ba_i$ with
$a_i\in F$ and $\mu_b$ not vanishing where it is evaluated. Then
\begin{equation}
  \label{eq:block-GRS}
  c_{j,b}=\mu_b(P_{j,b})\,q_j\bigl(\omega_j(P_{j,b})\bigr),
  \qquad
  q_j(T)=\sum_{i=0}^{\rho-1}f_i(\xi_j)\,a_i(Q_j)\,T^{\,i}\in\F_q[T]_\rho,
\end{equation}
so the restriction $C|_{\PP_j}$ is a generalized Reed--Solomon code: the polynomial $q_j$ carries
the message, while the nodes $\omega_j(P_{j,b})$ and the multipliers $\mu_b(P_{j,b})$ are fixed by
the construction. It leads to the following list of conditions.

\begin{definition}[Structure \Rmnum{1}]
  \label{def:SI}
  The construction ingredients satisfy \emph{Structure \Rmnum{1}} if there exist
  $a_0,\dots,a_{\rho-1}\in F$ and $\mu_1,\dots,\mu_s\in E^\times$ such that
  \begin{enumerate}
    \item[(SI.1)] $a_{i,b}=\mu_ba_i$ for all $i,b$, and $\mu_b(P_{j,b})\ne0$, $a_i(Q_j)\ne0$ for all
      $i,j,b$;
    \item[(SI.2)] each $z_j$ is regular at $Q_j$, the $\ell$ scalars $\xi_1,\dots,\xi_\ell$ are
      pairwise distinct, and $\ell\ge t+1$;
    \item[(SI.3)] each $\omega_j$ is regular at $P_{j,1},\dots,P_{j,s}$, the $s$ scalars
      $\omega_j(P_{j,1}),\dots,\omega_j(P_{j,s})$ are pairwise distinct, and $\rho\le s$;
    \item[(SI.4)] $s\ge(\rho-1)(\ell-t+1)$.
  \end{enumerate}
\end{definition}

The first consequence of the list is that a restriction on a fiber, or a repair group, vanishes only
in the trivial situation.

\begin{lemma}
  \label{lem:SI-block}
  Assume that (SI.1) and (SI.3) support, then the restriction $C|_{\PP_j}$ is zero if and only if
  $f_i(\xi_j)=0$ for every $i$.
\end{lemma}

\begin{proof}
  By \eqref{eq:block-GRS} the $b$-th coordinate of the restriction is
  $\mu_b(P_{j,b})q_j(\omega_j(P_{j,b}))$, where $q_j$ has degree less than $\rho\le s$. Since
  $\omega_j(P_{j,1}),\dots,\omega_j(P_{j,s})$ are $s$ distinct nodes, $q_j$ vanishes at all of them
  if and only if $q_j$ is the zero polynomial. By (SI.1) the multipliers $\mu_b(P_{j,b})$ are
  nonzero and the scalars $a_i(Q_j)$ are nonzero, so $q_j\equiv0$ if and only if $f_i(\xi_j)=0$ for
  every $i$.
\end{proof}

\begin{theorem}
  \label{thm:SI}
  Let the construction ingredients satisfy Structure \Rmnum{1}. Then the code $C$ of
  \eqref{eq:mp-ac code} has
  \begin{equation}
    \label{eq:params-SI}
    k=\rho t+1,\qquad d=s(\ell-t),\qquad (r,\delta)=\bigl(\rho,\ s-\rho+1\bigr),
  \end{equation}
  and it is optimal.
\end{theorem}

\begin{proof}
  \emph{Locality.} By \eqref{eq:block-GRS} the restriction code is
  $$
    C|_{\PP_j}=\Bigl\{\bigl(\mu_b(P_{j,b})\,q(\omega_j(P_{j,b}))\bigr)_{b=1}^s:\ \deg q<\rho\Bigr\},
  $$
  a generalized Reed--Solomon code with distinct nodes and nonzero multipliers, hence an
  $[s,\rho,s-\rho+1]$ MDS code. Therefore Lemma~\ref{lem:locality_criterion} shows that $C$ is an
  $(r,\delta)$-LRC with $r=\rho$ and $\delta=s-\rho+1$.

  \emph{Dimension.} If the restriction of a codeword vanishes on every $\PP_j$,
  Lemma~\ref{lem:SI-block} gives $f_i(\xi_j)=0$ for all $i,j$. Since the values
  $\xi_1,\dots,\xi_\ell$ are $\ell\ge t+1$ distinct scalars and each $f_i$ has degree at most $t$,
  every $f_i$ is the zero polynomial. Hence the encoding map $\Phi$ is injective and
  $k=\dim\mathcal{W}=\rho t+1$.

  \emph{Distance and optimality.} Let the information $\f\ne0$ and let
  $Z\subseteq\{\xi_1,\dots,\xi_\ell\}$ be the set of values at which $\f$ vanishes; write
  $u=|Z|\le t$. If $f_i=0$ for all $i\ge1$, then the word vanishes only on the $u$ fibers indexed by
  $Z$, so its weight is at least $(\ell-u)s\ge(\ell-t)s$. Otherwise some $f_i$ with $i\ge1$ is
  nonzero and has degree at most $t-1$, so $u\le t-1$; by Lemma~\ref{lem:SI-block} the word is
  nonzero on each of the other $\ell-u$ groups, where it has at most $\rho-1$ zero coordinates
  because it is a nonzero word of an $[s,\rho,s-\rho+1]$ MDS code. The number of zero coordinates is
  therefore at most
  $$
    us+(\ell-u)(\rho-1)\ \le\ (t-1)s+(\ell-t+1)(\rho-1)\ \le\ ts,
  $$
  where the last step is (SI.4). In both cases $d\ge s(\ell-t)$.

  Besides, since $k=\rho t+1$, we have $\ceil{k/\rho}=t+1$, and the right-hand side of
  \eqref{eq:singleton-type-bound} equals
  $$
    n-k+1-\bigl(\ceil{k/\rho}-1\bigr)(\delta-1)=\ell s-\rho t-t(s-\rho)=(\ell-t)s .
  $$
  That is, $d=s(\ell-t)$ and $C$ is optimal.
\end{proof}

\subsection{A Family from the Projective Line}

The first family keeps the base field $E$ rational, and its cover $F$ is a cyclic cover of the
projective line obtained from a Singer cycle.

Take $q$ odd, let $\nu\in\F_q$ be a nonsquare, and let $s$ satisfy
\begin{equation}
  \label{eq:singer-s}
  2s\mid q+1,\qquad 3\le s\le q-1 .
\end{equation}
Write $\eta^2=\nu$ and let $\alpha=u+v\eta\in\F_q(\eta)$ be an element of order $2s$ in the norm-one
group $\{\alpha:u^2-\nu v^2=1\}$, which is cyclic of order $q+1$. The Möbius transformation
\begin{equation}
  \label{eq:sigma}
  \sigma(x)=\frac{ux+\nu v}{vx+u}
\end{equation}
then has order $s$ and acts on $\Pone(\F_q)$ without fixed points: a finite fixed point would
satisfy $x^2=\nu$, and $\sigma(\infty)=u/v$; besides, no power $\sigma^i$ with $0<i<s$ can have one
either, since $\alpha^i\notin\F_q^\times$ for such $i$.

It follows that $E=\F_q(x)$ and $F=E^{\langle\sigma\rangle}$ form a Galois extension of degree $s$
with $F$ rational, and that the $q+1$ rational points of $\Pone$ fall into $(q+1)/s$ orbits of size
$s$, each of which is the fiber of a rational place of $F$ that splits completely in $E$.

We use $\ell=q$ labels and assign the $j$-th label to the $j$-th of these fibers, indices being
taken modulo $(q+1)/s$. Take
\begin{equation}
  \label{eq:singer-data}
  z_j\equiv\alpha_j\ \text{(constant)},\qquad
  \omega_j=\frac{1}{x-c_j},\qquad
  \tA=\mathds{1},
\end{equation}
where $\alpha_1,\dots,\alpha_q$ list $\F_q$ and $c_j\in\F_q$ is chosen outside the set of values
that $x$ takes on the fiber of $Q_j$; such a $c_j$ exists because the orbit has $s\le q-1$ points.
If the orbit contains the point at infinity, then $\omega_j$ vanishes there.

\begin{proposition}
  \label{prop:singer}
  If $1\le t\le q-1$, $1\le\rho\le s$, and $(\rho-1)(q-t+1)\le s$, the construction ingredients of
  \eqref{eq:singer-s}--\eqref{eq:singer-data} satisfy (SI.1)--(SI.4).
\end{proposition}

\begin{proof}
  For (SI.1) we take $a_i=\mu_b=1$: the matrix $\tA$ is the all-ones matrix, so
  $a_{i,b}=1=a_i\mu_b$, and both $a_i(Q_j)$ and $\mu_b(P_{j,b})$ equal $1$. For (SI.2), the constant
  $z_j\equiv\alpha_j$ is regular at every place, the $q$ scalars $\alpha_j$ are pairwise distinct,
  and $\ell=q\ge t+1$. For (SI.3), the choice of $c_j$ makes $\omega_j$ regular at the $s$ points of
  the orbit, where it takes the values $(x(P)-c_j)^{-1}$; these are distinct because $x$ is
  injective on $\Pone(\F_q)$, and $\rho\le s$ is part of the choice of parameters. Condition (SI.4)
  is the inequality $s\ge(\rho-1)(q-t+1)$.
\end{proof}

Applying Theorem~\ref{thm:SI} we obtain, without any further computation, we can obtain an optimal
LRC with parameters
\begin{equation}
  \label{eq:singer-params}
  \bigl[\,qs,\ \ \rho t+1,\ \ s(q-t)\,\bigr]_q-\bigl(\rho,\ s-\rho+1\bigr).
\end{equation}
Since $n=qs$ while $N(E)=q+1$, the length exceeds the number of rational places that are used, and
hence also the Hasse--Weil bound \eqref{eq:Hasse-Weil-Bound} for the projective line.

Writing $t=q-h$, condition (SI.4) becomes $s\ge(\rho-1)(h+1)$, and the relative distance is
$d/n=h/q$. Choosing $s=(q+1)/2$ and $\rho=\floor{1+s/(h+1)}$, the code has dimension $\rho(q-h)+1$,
so the rate satisfies
$$
  \frac{k}{n}\ \le\ \frac{1-h/q}{s}+\frac{1-h/q}{h+1}+\frac{1}{qs},
$$
and different choices of $h$ give different asymptotic behaviours: for fixed $h$ the relative
distance is $h/q$ while the rate reaches the order $O(1)$; for $h=s-1$ and $\rho=2$ the relative
distance tends to $1/2$ while the rate is of order $O(q^{-1})$.

\subsection{A Family from an Elliptic Curve}

The second family uses an elliptic curve. Fix $M\ge1$ and let $q\equiv-1\pmod{4M}$ be an odd prime
power with
\begin{equation}
  \label{eq:ell-params}
  s=\frac{q+1}{4M}\ge3 .
\end{equation}
Let $\mathcal{E}: y^2=x^3-x$ be the elliptic curve with function field $E=\F_q(x,y)$, and let $O$ be
its point at infinity.

Denote $\mathcal{E}(\F_q)$ as the elliptic group of all $\F_q$-rational places of $\mathcal{E}$, and
we first determine the order of this group. Since $q\equiv3\pmod 4$, $\chi(-1)=-1$, where $\chi$ is
the Legendre symbol over $\F_q$. Then
\begin{align}
  \sum_{x\in\F_q}\chi(x^3-x)&=\sum_{x\in\F_q}\chi((-x)^3-(-x))\\
  &=\sum_{x\in\F_q}\chi(-(x^3-x))\\
  &=-\sum_{x\in\F_q}\chi(x^3-x)=0,
\end{align}
thus $\#\mathcal{E}(\F_q)=1+\sum_{x\in\F_q}(1+\chi(x^3-x))=q+1=4Ms$.

Based on the structural properties of the groups of rational points of elliptic curves over finite
fields, we have $\mathcal{E}(\F_q)\cong \Z/n_1\Z\times\Z/n_2\Z$, where $n_1|n_2$ and $n_1n_2=q+1$.
Since $n_1 \mid n_2$, the second cyclic component $\Z/n_2\Z$ necessarily contains a subgroup of
order $n_1$. Therefore, the $n_1$-torsion subgroup of $\mathcal{E}(\F_q)$ is given by
$$
  \mathcal{E}(\F_q)[n_1] \cong \Z/n_1\Z \times \Z/n_1\Z.
$$
On the other hand, the full group $\mathcal{E}[n_1]$ of all $n_1$-torsion points of the elliptic
curve over the algebraic closure is itself isomorphic to $\Z/n_1\Z \times \Z/n_1\Z$. It follows that
all $n_1$-torsion points are rational over $\F_q$, i.e.,
$\mathcal{E}[n_1] \subseteq \mathcal{E}(\F_q)$. Equivalently, the Frobenius automorphism
$\phi: (x,y) \mapsto (x^q, y^q)$ satisfies $\phi(P) = P$ for every point $P \in E[n_1]$.

Meanwhile, the Weil pairing $e_{n_1}: \mathcal{E}[n_1] \times \mathcal{E}[n_1] \to \mu_{n_1}$ is a
non-degenerate bilinear pairing, where $\mu_{n_1}$ denotes the group of $n_1$-th roots of unity in
the algebraic closure. It satisfies the Galois equivariance property:
$$
  e_{n_1}\big(\phi(P), \phi(Q)\big) = \phi\big(e_{n_1}(P,Q)\big).
$$
Given $\phi(P) = P$ and $\phi(Q) = Q$, the left-hand side reduces to $e_{n_1}(P,Q)$, which yields
$$
  \phi\big(e_{n_1}(P,Q)\big) = e_{n_1}(P,Q).
$$
In other words, all $n_1$-th roots of unity are fixed by the Frobenius automorphism, meaning they
all belong to $\F_q^*$.

The multiplicative group $\F_q^*$ of the finite field has order $q-1$. Since the order of every
subgroup must divide the order of the ambient group, the inclusion $\mu_{n_1} \subseteq \F_q^*$
directly implies $n_1 \mid q-1$. Since we already have $n_1\mid q+1$, $n_1$ must be $2$, then we
yield
$$
  \mathcal{E}(\F_q)\cong\Z/2\Z\times\Z/((q+1)/2)\Z.
$$

Since $q+1=4Ms$, the subgroup $\mathcal{H}:=[2M]\mathcal{E}(\F_q)$ has order $s$, and we identify
$\mathcal{H}$ with the induced automorphism subgroup of $E$. Translation by the non-identity
elements of $\mathcal{H}$ fixes no rational place, hence $E/E^{\mathcal{H}}$ is an unramified Galois
extension of degree $s$, and
\begin{equation}
  \label{eq:ell-cover}
  F:=E^{\mathcal{H}},\qquad [E:F]=s,\qquad g_F=g_E=1 .
\end{equation}
The last equality is obtained by the Riemann--Hurwitz formula.

Define the functions
$$
  X=x+\sum_{T\in\mathcal{H}\setminus\{O\}}\bigl(x(P+T)-x(T)\bigr),
$$
$$
  Y=y+\sum_{T\in\mathcal{H}\setminus\{O\}}\bigl(y(P+T)-y(T)\bigr),
$$
It is easy to verify that both functions lie in $F$. At the place $Q_\infty:=O\cap F$, one has
$(X)_\infty=2Q_\infty$ and $(Y)_\infty=3Q_\infty$, so that $[F:\F_q(X)]=2$ and $F=\F_q(X,Y)$.

The $q+1$ rational points of $\mathcal{E}(\F_q)$ are partitioned into $4M$ cosets of $\mathcal{H}$,
each of size $s$, and each coset is the fiber of a rational place of $F$ that splits completely in
$E$. Choose one representative $T_a$ from each coset ($0\le a<4M$) and enumerate
$\mathcal{H}=\{H_1=O,H_2,\dots,H_s\}$. Let $\ell=q$, for $j\equiv a\bmod 4M$, $1\le j\le \ell$, take
$P_{j,b}:=T_a+H_b$.

Let $\theta$ be a generator of $\F_q^\times$, and let $\alpha_1, \dots, \alpha_q$ enumerate the
elements of $\F_q$. Define
$$
  z_j \equiv \alpha_j, \quad A_t \equiv \boldsymbol{1}_{r\times s},
$$
and set $\omega_j(P_{j,b}) = \alpha_j + \theta^{b-1}$. We will show via an explicit construction
that such $\omega_j$ can always be chosen.

For a rational point $R=(u,v)\ne O$ of $E$, put
$$
  I_R=\frac{\bigl(1-(x-u)^{q-1}\bigr)\bigl(1-(y-v)^{q-1}\bigr)}{1+(x^q-x)^{q-1}},
  \qquad
  I_O=1-\sum_{R\ne O}I_R ,
$$
where the sum runs over the rational points different from $O$. At any finite rational point of $E$,
the denominator of $I_R$ equals $1$, and the numerator equals $1$ exactly at $R$ and $0$ at any
other finite rational places. At the infinite place $O$, the numerator has pole order at most
$5(q-1)$, whereas the denominator has pole order $2q(q-1)$, so every $I_R$ is regular at each
rational point, and satisfies $I_R(R')=1$ if $R=R'$ and $0$ otherwise. Set
\begin{equation}
  \label{eq:ell-data}
  \phi=\sum_{a=0}^{4M-1}\sum_{b=1}^s\theta^{\,b-1}I_{T_a+H_b},
  \qquad
  \omega_j=\alpha_j+\phi,
  \qquad
  \tA=\mathds{1}.
\end{equation}
Then $\omega_j$ is regular on the fiber of $Q_j$ and takes there the $s$ values
$\alpha_j+\theta^0,\dots,\alpha_j+\theta^{s-1}$, which are pairwise distinct because $\theta$ has
order $q-1$ and $s=(q+1)/(4M)\le q-1$.

\begin{proposition}
  \label{prop:ell}
  Let $q$, $M$, $s$ be as in \eqref{eq:ell-params}, let
  $$
    2\le r\le\floor{s/2}+1,\qquad 1\le h\le\floor{\tfrac{s}{r-1}}-1,
  $$
  and take $\rho=r$ and $t=q-h$. Then the construction ingredients of
  \eqref{eq:ell-cover}--\eqref{eq:ell-data} satisfy (SI.1)--(SI.4).
\end{proposition}

\begin{proof}
  (SI.1) holds with $a_i=\mu_b=1$, since $\tA$ is the all-ones matrix. For (SI.2), the constant
  $z_j\equiv\alpha_j$ is regular everywhere, the values $\alpha_j$ are pairwise distinct, and
  $\ell=q\ge t+1=q-h+1$ because $h\ge1$. For (SI.3), $\phi$ is regular at all rational points, so
  $\omega_j$ is regular on the fiber, where it takes the distinct values listed above; and
  $\rho=r\le\floor{s/2}+1\le s$. Finally (SI.4) reads $(r-1)(h+1)\le s$, which is exactly the upper
  bound imposed on $h$.
\end{proof}

Theorem~\ref{thm:SI} now gives an optimal LRC with parameters
\begin{equation}
  \label{eq:ell-final}
  \bigl[\,qs,\ \ r(q-h)+1,\ \ hs\,\bigr]_q-\bigl(r,\ s-r+1\bigr),
\end{equation}
Since $g_E=1$, the Hasse--Weil bound reads $N(E)\le(\sqrt{q}+1)^2$, whereas $n=qs=q(q+1)/(4M)$
exceeds it for all sufficiently large $q$; the length is again larger than the number of rational
places used.

\section{Structure \Rmnum{2} and Explicit Families}
\label{sec:structure2}

In the previous chapter, we presented a concise and easily verifiable structure, and gave two
families of explicit examples. However, its conditions force both $\ell$ and $s$ to be at most $q$,
so the code length is at most $O(q^2)$. In this chapter, we present a structure that can overcome
this limitation, and then give an explicit example whose code length reaches $O(q^3)$.
Correspondingly, compared with the previous structure, this one is more complex and slightly harder
to verify.

\subsection{Structure \Rmnum{2} and the Parameters of the Code}

Before presenting the new structure, we first introduce the following notation. For each
$1\le j\le \ell$, define the \textbf{local matrix}
$$
  B_j:=\bigl((a_{i,b}\omega_j^{,i})(P_{j,b})\bigr)_{0\le i<\rho,\ 1\le b\le s}\in F^{\rho\times s}.
$$
Then the restriction of the codeword corresponding to the message vector $\f$ to the fiber $\PP_j$
is $\f(\xi_j)B_j$.

Denote by $m(\xi):=\#\{j\in [1,\ell] \mid \xi_j=\xi\}$ the \textbf{multiplicity} of $\xi\in F$.
Choose the $t$ distinct values of $\xi$ with the largest multiplicities to form $\Xi_t$ (if there
are fewer than $t$ such values, we take the entire set $\{\xi_j\}_{j=1}^\ell$), and define
$$
  M_t=\sum_{\xi\in\Xi_t}m(\xi),\quad \kappa=\max_\xi m(\xi).
$$
In addition, take $s$ distinct non-zero elements $\{\theta_b\}_{b=1}^s$ in $F$, let $r$ be a
positive integer no greater than both $\rho$ and $s$, and define the $r\times s$ Vandermonde matrix
$$
  \Theta=(\theta_b^v)_{1\le b\le s}^{0\le v\le r-1}\in F^{r\times s}.
$$

\begin{definition}[Structure \Rmnum{2}]
  \label{def:SII}
  Let notations be as above. The construction ingredients satisfy \emph{Structure \Rmnum{2}} if:
  \begin{enumerate}
    \item[(SII.1)] the matrix $B_j$ satisfies $B_j=W_j\Theta$ for every $j$, where $W_j$ is a
      $\rho\times r$ matrix with rank $r$;
    \item[(SII.2)] for every value $\xi$ of multiplicity $\kappa$, all the columns of all the
      matrices $W_j$ with $\xi_j=\xi$ span $\F_q^\rho$, and there is a label with $\xi_j\notin\Xi_t$
      whose first row in $W_j$ is not zero;
    \item[(SII.3)] $M_t=\ell-1$, and
      \begin{equation}
        \label{eq:SII-mom1}
        \sum_{j=1}^\ell(W_j)_{iv}\,g(\xi_j)=0
      \end{equation}
      for every $i$, every $v\in\{1,\dots,r-1\}$ and every polynomial $g$ of degree $<t+1$ if $i=0$
      and of degree $<t$ otherwise;
    \item[(SII.4)] $\rho=\kappa r$, $M_t=\kappa t$, and $(w+1)(s-\varrho+1)\ge ws$.
  \end{enumerate}
\end{definition}

As in the first structure, the first thing to know is when such a restriction $c|_{\PP_j}$ vanishes.

\begin{lemma}
  \label{lem:SII-block}
  Assume (SII.1) holds. Then the restriction of a codeword $c|_{\PP_j}$ is zero if and only if
  $\f(\xi_j)W_j=0$.
\end{lemma}

\begin{proof}
  By (SII.1), $c|_{\PP_j}=\f(\xi_j)B_j=\f(\xi_j)W_j\Theta$. Since $\Theta$ is a Vandermonde matrix,
  it has a right inverse, thus $c|_{\PP_j}$ yields $\f(\xi_j)W_j=0$.
\end{proof}

\begin{theorem}
  \label{thm:SII}
  Let the construction ingredients satisfy Structure \Rmnum{2}. Then the code $C$ of
  \eqref{eq:mp-ac code} has parameters
  \begin{equation}
    \label{eq:params-SII}
    [\ell s,\rho t+1,s]_q-(r,s-r+1),
  \end{equation}
  and it is optimal, that is, it attains the bound \eqref{eq:singleton-type-bound}.
\end{theorem}

\begin{proof}
  \emph{Locality.} In exactly the same manner as Structure \Rmnum{1}, we can obtain that the
  restricted code $C|_{\PP_j}$ is a generalized Reed--Solomon code with parameters
  $[s, r, s-r+1]_q$, so $C$ is an $(r, s-r+1)$-LRC.

  \emph{Dimension.} Assume that $\Phi(\f) = 0$. By Lemma~\ref{lem:SII-block}, each $\f(\xi_j)$ is
  orthogonal to all columns of $W_j$. For any $\xi\in\Xi_t$, by SII.2, the set of all columns of
  those $W_j$ with $\xi_j = \xi$ spans $F^\rho$. It follows that $\f(\xi) = 0$.

  For each $i\ge 1$, $f_i$ has $t$ distinct roots and its degree is less than $t$, hence $f_i = 0$.
  The remaining $f_0$ takes the form $f_0 = c\prod_{\xi\in\Xi_t}(T-\xi)$ for some $c\in F$. Choose
  an index $j$ such that the first row of $W_j$ is non-zero under SII.2 and $\xi_j\notin\Xi_t$. Then
  $\f(\xi_j)W_j = 0$ yields $f_0(\xi_j) = 0$, which forces $c = 0$. Therefore, $\ker(\Phi) = 0$, and
  $k = \dim W = \rho t + 1$.

  \emph{Distance.} Take a non-zero message $\f$, and let $D = \{j : \f(\xi_j) W_j \ne 0\}$ with
  $m = |D| \ge 1$. When $m = 1$, we have
  $$
    \sum_{j=1}^\ell \sum_{i=0}^{\rho-1} (W_j)_{iv} f_i(\xi_j)
      = \sum_{i=0}^{\rho-1} \left( \sum_{j=1}^\ell (W_j)_{iv} f_i(\xi_j) \right)
      = 0,
      \quad 1 \le v \le r-1
  $$
  where the last equality follows from Condition SII.3. Meanwhile,
  $\sum_{i=0}^{\rho-1} (W_j)_{iv} f_i(\xi_j)$ is exactly the $v$-th coordinate of the vector
  $\f(\xi_j) W_j$. The case $m = 1$ implies that there is a unique $j$ satisfying
  $\f(\xi_j) W_j \ne 0$, so the above equation reduces to
  $$
    \sum_{i=0}^{\rho-1} (W_j)_{iv} f_i(\xi_j) = 0, \quad 1 \le v \le r-1.
  $$
  Therefore, the expression is non-zero only for $v = 0$. It follows from
  $\Phi(\f)|_{\PP_j} = \f(\xi_j) W_j \Theta$ that this codeword is non-zero at all $s$ places of
  $\PP_j$, and hence $\operatorname{wt}(c) = s$.

  When $m \ge 2$, each non-zero fiber contributes at least $s-r+1$ to the Hamming weight. By SII.4,
  we obtain
  $$
    \operatorname{wt}(c) \ge 2(s-r+1) \ge s.
  $$
  In summary, the Hamming weight of every non-zero codeword is at least $s$, which gives $d \ge s$.
  Evaluating the Singleton-type bound yields the reverse inequality, that is, $d = s$ and $C$ is
  optimal.

\end{proof}

\subsection{A Family from Artin--Schreier Extensions}

Let $q$ be an arbitrary odd prime power, and let $F = \F(x)$ and $E = F(y)$, where
$$
  y^q - y = (x^q - x)x =: H(x).
$$
Let $P$ be a place lying above the place at infinity, with ramification index $e$. Since
$\deg H = q+1$, we have $v_P(H) = -(q+1)e < 0$, which implies $v_P(y) < 0$, and
$$
  q v_P(y) = -(q+1)e.
$$

The identity $\gcd(q, q+1) = 1$ implies $q \mid e$. Combined with $e \le [E:F] \le q$, it follows
that the field extension has degree $q$ and the place at infinity is totally ramified. The maps
$y \mapsto y + c$ for $c \in F$ give all $q$ automorphisms.

At $x = a \in F$, we have $H(a) = 0$. The polynomial $Y^q - Y$ also has $q$ distinct roots over $F$,
yielding $q$ rational places $(a, b)$ with $b \in F$.

Let $s=q$, $t=q-1$, $\kappa=q$, $\rho=qr$, where $2\le r\le (q+2)/2$. Enumerate
$F=\{\theta_1,\cdots,\theta_q\}$. For all $1\le j\le \ell$, define $z_j = x$ and $\omega_j = 1$.

We reindex the label $j$ and the places $P_{j,b}$ as in the following table:
$$
  \renewcommand{\arraystretch}{1.2}
  \begin{array}{lccc}
    \toprule
    \text{Label }j & \xi_j & \text{The }b\text{-th place }P_{(a,\beta),b} & \text{Fiber reuse multiplicity} \\
    \midrule
    (a,\beta),\ a\in \F_q^\times,\ 0\le\beta<q & a & (a,\theta_{\beta+1}+\theta_b) & q \\
    \star & 0 & (0,\theta_b) & 1 \\
    \bottomrule
  \end{array}
$$

It follows that
$$
  \ell = q(q-1)+1, \quad \Xi_t = F^\times, \quad M_t = q(q-1) = \kappa t.
$$

Since $\rho = qr$, every $i$ with $0\le i\le \rho-1$ can be uniquely written as $i = ru + v$, where
$0\le u < q$ and $0\le v < r$. We divide the $\rho$ polynomials in a message $\f$ equally into $q$
\textbf{sub-messages}, where $f_{ru+v}$ is precisely the $v$-th polynomial in the $u$-th
sub-message.

Take $a_{ru+v,b} \in E$ such that
\begin{equation}
  \label{a_ru+v}
  a_{ru+v,b}(P_{j,b}) =
  \begin{cases}
    \delta_{\beta,u}\, \theta_b^v, & j = (a,\beta),\ a\ne 0, \\
    \theta_b^v, & j = \star.
  \end{cases}
\end{equation}
We claim that such elements $a_{ru+v,b}$ can always be chosen.

For any $0\le u<q$, let
\begin{equation}
  \label{eq:Lam}
  \Lambda_u(T):=\prod_{c\in\F_q,\ c\ne \theta_{u+1}}\frac{T-c}{\theta_{u+1}-c}\in \F_q[T],
\end{equation}
then $\Lambda_u(T)$ equals $1$ at $T=\theta_{u+1}$ and $0$ at the other elements of $\F_q$, and put
\begin{equation}
  \label{eq:as-A}
  a_{ru+v,b}=\Bigl(x^{q-1}\,\Lambda_u\bigl(y-\theta_b\bigr)+1-x^{q-1}\Bigr)\theta_b^{\,v},
  \qquad 0\le u<q,\quad 0\le v<r .
\end{equation}
It is easy to verify that this $a_{ru+v,b}$ satisfies \eqref{a_ru+v}. We then take
$\tA=(a_{i,b})_{\rho\times s}$, $i=ru+v$.

\begin{proposition}
  \label{prop:as}
  The construction ingredients defines as above satisfy (SII.1)--(SII.4).
\end{proposition}

\begin{proof}
  For (SII.1), let $e_\beta \in \F_q^q$ be the standard unit column vector corresponding to $\beta$,
  let $\mathbf{1}$ be the all-ones column vector, and let $I_r$ be the $r\times r$ identity matrix.
  Define
  $$
    W_{(a,\beta)} = e_\beta \otimes I_r, \qquad W_\star = \mathbf{1} \otimes I_r.
  $$
  The former contains a single block $I_r$ at the position corresponding to $\beta$, while the
  latter consists of $q$ copies of $I_r$ stacked vertically. Both are $qr \times r$ matrices of full
  column rank. Multiplying them by $\Theta = (\theta_b^v)_{v,b}$ yields $B_j$.

  For (SII.2), fix an $a\ne0$. Concatenating $W_{(a,0)},\dots,W_{(a,{q-1})}$ horizontally gives
  $I_{qr}$, where $\rho=qr$, so their columns span $\F_q^\rho$. The label $\star$ satisfies
  $\xi_\star=0\notin\Xi_t=\F_q^\times$, and its first row is nonzero.

  For (SII.3), fix $i$ and $v$ with $0\le i<\rho$ and $1\le v<r$. If $i\not\equiv v\pmod{r}$, then
  $(W_j)_{iv}=0$ for all $j$; otherwise $i=ru+v\ne0$. For any polynomial $g$ satisfying
  $\deg g < t = q-1$, we have
  $$
    \sum_j (W_j)_{iv} g(\xi_j) = \sum_{a\in F^\times} g(a) + g(0)
    = \sum_{a\in F} g(a) = 0.
  $$

  For (SII.4), we already have $\rho=qr=\kappa r$ and $M_t=q(q-1)=\kappa t$. The inequality
  $2(q-r+1)\ge q$ is equivalent to $r\le(q+2)/2$, which is just what we set.
\end{proof}

Then, by theorem~\ref{thm:SII}, we obtain an optimal LRC with parameters
\begin{equation}
  \label{eq:as-final}
  \bigl[\,q^3-q^2+q,\ \ qr(q-1)+1,\ \ q\,\bigr]_q-\bigl(r,\ q-r+1\bigr).
\end{equation}
Its rate is $(qr(q-1)+1)/(q^3-q^2+q)$ and the relative distance is $1/(q^2-q+1)$. If we choose
$r=(q+2)/2$, then the rate reach the order $O(1)$. The code length is $q^3-q^2+q$, which is of order
$O(q^3)$.

\begin{remark}
  The construction of this code has a more intuitive presentation. On the fiber $\PP_j$ with
  $j=(a,\beta)$, a single codeword takes the form
  $$
    c_{(a,\beta),b} = \sum_{v=0}^{r-1} f_{r\beta+v}(a) \theta_b^v.
  $$
  In other words, after splitting a long message $\f$ into multiple sub-messages, each ordinary
  fiber is only used to encode one sub-message; when the codeword vanishes on all ordinary fibers,
  it is made non-zero everywhere on the star fiber, so as to improve the minimum distance.

\end{remark}

\section{Conclusion}
\label{sec:conclusion}

In this paper we developed a matrix-product algebraic-curve framework for constructing locally
repairable codes via algebraic curves. The conventional function space of an AG code is replaced by
a function-value matrix-product code, in which the coordinate functions are linear combinations of
the message polynomials with coefficients taken from a matrix $\tA\in E^{\rho\times s}$, and each
coordinate function is evaluated only at the places of one fiber.

To derive formulas for the code parameters, we isolated two structures of the construction
ingredients. Structure~\Rmnum{1} requires the columns of $\tA$ to be proportional to one another,
the values $z_j(Q_j)$ to be pairwise distinct, and the values of $\omega_j$ on the fiber to be
pairwise distinct. Under these conditions, the restriction of the code to a fiber is a generalized
Reed--Solomon code, and counting the zeros of the polynomials $q_j$ gives $k=\rho t+1$,
$d=s(\ell-t)$ and locality $(\rho,s-\rho+1)$, with optimality following from the same count.
Structure~\Rmnum{2} replaces the proportionality of the columns by the factorization $B_j=W_j\Theta$
of the matrix of evaluations through a fixed Vandermonde matrix. It gives $k=\rho t+1$, $d=s$ and
locality $(r,s-r+1)$.

The two structures are complementary in what they cost. Structure~\Rmnum{1} is by far the simpler of
the two, but the distinctness of the values forces $\ell\le q$ and $s\le q$, so that every optimal
code satisfying it has length at most $q^2$. Structure~\Rmnum{2} pays for the larger length with
much more complex conditions. However, once they are checked, the parameters are again obtained by a
formula.

Accompanied with the two structures, three families were presented. The family via the projective
line has parameters $[qs,\rho t+1,s(q-t)]_q-(\rho,s-\rho+1)$. It allows $s$ to reach
$\frac{q+1}{2}$, hence the code length reaches the order $O(q^2)$. Its relative distance and its
rate can be tuned against each other, one of them being of constant order while the other is of
order $O(q^{-1})$, and the relative distance can be brought arbitrarily close to $1/2$.

The family via the elliptic curve $y^2=x^3-x$ has parameters $[qs,r(q-h)+1,hs]_q-(r,s-r+1)$. By
changing the value of $h$, the code rate and relative distance can alse be turned against each
other, just the same as the family via the projective line.

The two families above are constructed under Structure~\Rmnum{1}. The family from Artin--Schreier
extensions is constructed under Structure~\Rmnum{2}, and has parameters
$[q^3-q^2+q,qr(q-1)+1,q]_q-(r,q-r+1)$ with $2\le r\le(q+2)/2$, thus length of cubic order, rate any
constant below $1/2$ and relative distance $1/(q^2-q+1)$.

\nocite{Silverman}
\bibliographystyle{mpac}
\bibliography{references}
\end{document}